\documentclass[11pt,a4paper]{article}
\usepackage[T1]{fontenc}
\usepackage[utf8]{inputenc}
\usepackage{lmodern}
\usepackage{amsmath,amssymb,amsthm,mathtools}
\usepackage[margin=2.5cm]{geometry}
\usepackage[numbers,sort&compress]{natbib}
\usepackage{enumitem,microtype}
\usepackage{xcolor}
\usepackage[colorlinks=true,linkcolor=blue,citecolor=blue,urlcolor=blue]{hyperref}
\providecommand{\doi}[1]{\href{https://doi.org/#1}{\nolinkurl{doi:#1}}}
\allowdisplaybreaks
\newcommand{\E}{\mathbb E}

\newcommand{\R}{\mathbb R}
\newcommand{\N}{\mathbb N}
\newcommand{\ind}{\mathbf 1}
\newcommand{\Var}{\operatorname{Var}}
\newcommand{\Cov}{\operatorname{Cov}}
\newcommand{\osc}{\operatorname{osc}}
\newcommand{\la}{\langle}
\newcommand{\ra}{\rangle}
\newcommand{\bg}{\mathbf g}
\newtheorem{thm}{Theorem}[section]
\newtheorem{prop}[thm]{Proposition}
\newtheorem{lemma}[thm]{Lemma}
\theoremstyle{remark}
\newtheorem{remark}[thm]{Remark}
\numberwithin{equation}{section}
\title{The replica-symmetric formula for the Shcherbina--Tirozzi model}
\author{Francesco Camilli\thanks{Corresponding author.
\href{mailto:francesco.camilli2@unibo.it}{\texttt{francesco.camilli2@unibo.it}}}, Pierluigi Contucci, Emanuele Mingione\\[3pt]
\small Department of Mathematics, Alma Mater Studiorum--Universit\`a di Bologna\\
\small Piazza di Porta San Donato 5, 40126 Bologna, Italy}
\hypersetup{pdftitle={The replica-symmetric formula for the Shcherbina--Tirozzi model},
 pdfauthor={Francesco Camilli, Pierluigi Contucci, Emanuele Mingione}}
\date{}
\begin{document}
\maketitle

\begin{abstract}
We determine the limiting quenched pressure of the Shcherbina--Tirozzi model with a concave nonpositive utility, bounded first and second derivatives, quadratic confinement, and a Gaussian external field, at every pattern density. The pressure is the max--min of Talagrand's replica-symmetric functional, with no uniqueness assumption on the self-consistency equations. The lower bound follows from our earlier adaptive interpolation. For the upper bound we fix the self-overlap, prove a replica-symmetric bound on the sphere, where log-concavity is lost, and then remove the radial constraint. Independently of these bounds, and in the density range of the available cavity estimates, we prove that the pressure is asymptotically the same functional evaluated at the physical overlap pair. Together with the pressure formula, this gives convergence of the physical pair and shows that its limit realizes the max--min.
\end{abstract}

\section{Introduction}\label{sec:intro}

The perceptron is one of the simplest models of learning from examples. Since the work of Rosenblatt and Cover~\cite{Rosenblatt1958,Cover1965}, it has also provided a concrete setting in which to study high-dimensional random geometry. Gardner's analysis of its storage properties~\cite{Gardner1988} introduced the overlap parameters that remain central to its statistical mechanics. In the continuous-spin model studied by Shcherbina and Tirozzi~\cite{ShcherbinaTirozzi2003}, concavity gives strong control of the Gibbs measure. Turning this control into a formula for the pressure nevertheless leaves a difficulty: the self-consistency equations may have more than one solution.

Talagrand developed this analysis in Chapter~3 of~\cite{Tala_vol1}. For a concave utility and quadratic confinement, he proved concentration of the self-overlap and the overlap between two replicas. His cavity estimates show that their expectations approximately solve the replica-symmetric equations. Research Problem~3.1.2 asks for the limiting pressure; the discussion preceding Research Problem~3.2.13 also asks whether it is asymptotically the replica-symmetric functional evaluated at this physical pair. Uniqueness of the equations would identify the relevant solution, but general conditions ensuring uniqueness are themselves part of the latter research problem.

Variational interpolation offers a way to identify the pressure without first proving uniqueness~\cite{DBMNL,CamilliMismatch}. In generalized linear models, Barbier et al.~\cite{JeanGLM_PNAS} used adaptive interpolation to derive the limiting free entropy and the associated optimal estimation and generalization errors. Generalized linear models also arise in the information-theoretic reduction of Bayesian deep neural networks~\cite{CamilliCOLT25}. Our paper~\cite{CCGM26}, first posted in August 2026, developed variational bounds for perceptrons with Gaussian-mixture inputs and separable log-concave priors. The bounds share a common potential, whose stationary points solve the self-consistency equations, but differ in the order of their outer optimizations. Matching them remained open even in the present specialization.

Here we address both the variational formula and the identification of the physical overlaps. Our two main contributions are:
\begin{enumerate}[label=(\roman*),leftmargin=*]
\item \emph{The replica-symmetric pressure formula.} We determine the limiting pressure of the Shcherbina--Tirozzi model with concave utility, quadratic confinement, and a Gaussian external field, at every fixed positive pattern density. This is the limit whose computation is the object of~\cite[Research Problem~3.1.2]{Tala_vol1}, under the assumptions stated there. The result is a max--min formula involving only the self-overlap and replica overlap. It does not require uniqueness of the self-consistency equations.

\item \emph{The pressure at the physical pair and its variational characterization.} We identify the finite-size pressure, up to a vanishing error, with the replica-symmetric functional evaluated at the physical overlap pair. This is the identity discussed before~\cite[Research Problem~3.2.13]{Tala_vol1}. It is proved independently of the variational bounds and of the recent results on perceptron pressures recalled below. Combining it with the pressure formula, we obtain convergence of the physical pair and show that its limit realizes the max--min. These statements hold for pattern densities below ten, the range of Talagrand's cavity estimates, where this bound is adopted to avoid inessential complications. They do not assume uniqueness of the replica-symmetric equations.
\end{enumerate}

The limit in (i) has also been the subject of recent work on perceptron models. The manuscripts released by OpenAI in October 2026~\cite{OpenAISphere26,OpenAIIsing26} treat the spherical and Ising perceptrons. The working draft~\cite{FuSohn26} gives, for Gaussian spins and globally Lipschitz utilities, a formula for the limiting pressure as an optimization over overlap paths. Our variational bounds~\cite{CCGM26} were posted two months earlier. In the concave class, the present paper proves that the solution is replica-symmetric, identifies its optimizers with the physical overlaps, and uses neither Hamilton–Jacobi comparison theory nor the variational formulas of those works. Section~\ref{sec:related} gives a detailed comparison.

A main obstacle to matching our earlier bounds was the dependence on the self-overlap. At fixed self-overlap, the scalar pattern functional $\Psi_u(\rho,\cdot)$ appearing in~\cite{CCGM26} is concave in the replica overlap. Its Ruelle probability cascade extension can likewise be bounded above by its value at the average overlap. No analogous concavity in the self-overlap ($\rho$ in the first argument above) is available. Fixing the latter makes this overlap structure usable, but the resulting spherical measure is no longer log-concave, so the Brascamp--Lieb estimates cease to apply.

The works of October 2026 recalled above led us to reconsider the upper interpolation at fixed self-overlap. We combine a direct interpolation at fixed radius with Ghirlanda--Guerra identities~\cite{GhirlandaGuerra98,Pan13} and Mourrat's approximate synchronization estimate~\cite{Mou21}. The pattern functional serves as the energy term in this comparison, and its cascade flattening inequality yields a replica-symmetric upper bound despite the loss of log-concavity. The resulting bound at fixed radius holds for every bounded Lipschitz utility and every reference measure on the sphere. We then remove the radial constraint by the established localization strategy used by Panchenko for vector spin glasses~\cite{PanchenkoVector18}. This gives the upper bound in the order needed to match the adaptive lower bound of~\cite{CCGM26}.

The physical-pair identity follows by a separate argument combining pressure regularity with the cavity equations. Brascamp--Lieb estimates control the pressure gradient uniformly in the system size. Stationarity at a limiting physical pair then makes the pressure and the replica-symmetric functional have the same derivative in the confinement parameter. Their difference is determined by the large-confinement limit. This argument identifies the physical value without first establishing the variational formula or selecting a unique solution of the self-consistency equations.

The role of the self-overlap as a variational parameter also appears in our analysis of the Hopfield model with Gaussian patterns~\cite{CCMHopfield26}, where radial localization plays a crucial role.

In forthcoming work, we develop a general method for upper bounds in spin glasses and a broad class of perceptron models~\cite{CCGMUpperBounds26,UnifiedNonconvexSpinGlasses}. Here we have chosen the direct argument available under the present assumptions.

Section~\ref{sec:results} states the model and results and places them in relation to earlier work. Section~\ref{sec:proofs} contains the proofs, ending with the physical-pair argument. The appendices collect the concentration and synchronization estimates.

\paragraph{AI use statement.}
The strategy and the scientific ideas are the authors' own. ChatGPT (OpenAI) and Claude (Anthropic) were used to revise and reorganize parts of the text and to review the arguments adversarially, which led to some improvements in the technical lemmas. The authors verified all arguments and take full responsibility for the content.

\section{Model and main results}\label{sec:results}

Let the entries of the matrix $G$ and the vector $\bg$ be independent standard Gaussian variables. The rows of $G$ are indexed by the patterns, and $\bg$ is independent of them. We consider
\begin{align}
 -H_N(\sigma) &=\sum_{\mu=1}^{M_N}u\left(\frac{G_\mu\cdot\sigma}{\sqrt N}\right) +h\bg\cdot\sigma-\kappa\|\sigma\|^2, &\sigma&\in\R^N,\label{eq:model}\\
  Z_N&=\int_{\R^N}e^{-H_N(\sigma)}\,d\sigma, &p_N&=\frac1N\E\log Z_N.\label{eq:pressure}
\end{align}
Throughout the paper we assume, for a finite constant $D$,
\begin{align}
 &\kappa>0,\qquad h\ge0,\qquad \alpha_N:=M_N/N\longrightarrow\alpha\in(0,\infty), \nonumber\\
  &u\in C^2(\R),\qquad u\le0,\qquad u\text{ concave},\label{eq:H}\\
  &u(x)\ge-D(1+|x|),\qquad |u'(x)|\le D,\qquad |u''(x)|\le D. \nonumber
\end{align}
These are the assumptions of~\cite[Theorem~3.1.1]{Tala_vol1}. The bracket $\langle\cdot\rangle$ denotes the Gibbs average, including independent replicas when needed. Their overlaps and their quenched means are
\begin{align}
 Q_{ab}&=\frac{\sigma^a\cdot\sigma^b}{N}, &q_N&=\E\la Q_{12}\ra, &\rho_N&=\E\la Q_{11}\ra.\label{eq:physical}
\end{align}
In particular the replica overlap mean is nonnegative.

Let $z$ and $\xi$ be independent standard Gaussians. We use the scalar functions
\begin{align}
 f(x,s)&=\log\E_\xi e^{u(x+\sqrt s\,\xi)},\qquad s\ge0,\label{eq:f}\\
  \Psi_u(\rho,q)&=\E_z f(\sqrt q\,z,\rho-q),\qquad 0\le q\le\rho.\label{eq:Psi}
\end{align}
On the domain $0\le q<\rho$, Talagrand's replica-symmetric functional is
\begin{align}
 F(\rho,q) &=\alpha\Psi_u(\rho,q)+\frac{q}{2(\rho-q)} +\frac12\log(\rho-q)-\kappa\rho+\frac{h^2}{2}(\rho-q). \label{eq:F}
\end{align}
The additive normalization below comes from Lebesgue measure on the spins. Set
\begin{align*}
 C_0=\frac12\log(2\pi e).
\end{align*}

\begin{thm}[Pressure formula]\label{thm:main}
Under~\eqref{eq:H}, the limiting quenched pressure exists and equals
\begin{align}
 P:=\lim_{N\to\infty}p_N =C_0+\max_{\rho>0}\ \min_{0\le q<\rho}F(\rho,q). \label{eq:main}
\end{align}
The outer maximum and each inner minimum are attained.
\end{thm}

To state the result on the physical pair, define
\begin{align}
 r(\rho,q)&=\alpha\E f_x(\sqrt q\,z,\rho-q)^2,\nonumber\\
  \delta(\rho,q)&=-\alpha\E f_{xx}(\sqrt q\,z,\rho-q).\label{eq:rdelta}
\end{align}
In this notation the replica-symmetric equations are
\begin{align}
 \rho-q&=\frac1{2\kappa+\delta(\rho,q)}, &q&=\big(r(\rho,q)+h^2\big)(\rho-q)^2.\label{eq:RS}
\end{align}
They are equivalent to the cavity equations of~\cite[(3.69), (3.76), (3.77)]{Tala_vol1}. Its conjugate parameters are related to ours by $r-\bar r=\delta$.

\begin{thm}[Physical pair]\label{thm:physical}
Assume~\eqref{eq:H} and $\alpha<10$. Then
\begin{enumerate}[label=(\roman*),leftmargin=*]
 \item The pressure is asymptotically the functional at the physical pair:
 \begin{align}
 p_N-F(\rho_N,q_N)\longrightarrow C_0.\label{eq:physicalvalue}
\end{align}
This statement is proved independently of Theorem~\ref{thm:main}.
 \item The physical pair converges to a solution of~\eqref{eq:RS}:
 \begin{align}
 (\rho_N,q_N)\longrightarrow(\rho_*,q_*),\qquad 0\le q_*<\rho_*. \label{eq:pairlimit}
\end{align}
 \item The limiting pressure is continuously differentiable in the
confinement and field parameters, with
 \begin{align}
 P&=C_0+F(\rho_*,q_*), &\rho_*&=-\partial_\kappa P, &\rho_*-q_*&=\frac{\partial_hP}{h}\quad(h>0). \label{eq:physicalderivatives}
\end{align}
 \item The limiting pair realizes the max--min in~\eqref{eq:main}:
 \begin{align}
 \rho_*&\in\operatorname*{argmax}_{\rho>0} \min_{0\le q<\rho}F(\rho,q), &q_*&\in\operatorname*{argmin}_{0\le q<\rho_*}F(\rho_*,q). \label{eq:physicaloptimizer}
\end{align}
\end{enumerate}
\end{thm}

The density restriction $\alpha<10$ in Theorem~\ref{thm:physical} is inherited from the cavity estimates~\cite[Propositions~3.2.4 and~3.2.12]{Tala_vol1}, where the bound on the number of patterns is $M\le10N$. Their higher-derivative assumptions will be removed by smoothing the utility. Theorem~\ref{thm:main} has no such density restriction. We do not extend those cavity estimates beyond their stated range here. Theorem~\ref{thm:physical} identifies the maximizing radius selected by the Gibbs measure; it does not assert uniqueness of the maximizer in~\eqref{eq:main} or of all solutions of~\eqref{eq:RS}.

\begin{remark}
For a constant utility the model is explicit:
\begin{align}
 p_N&=\alpha_Nu(0)+\frac12\log\frac\pi\kappa+\frac{h^2}{4\kappa}, &q_N&=\frac{h^2}{4\kappa^2}, &\rho_N&=\frac1{2\kappa}+q_N.\label{eq:constant}
\end{align}
Direct substitution verifies both theorems. We may therefore assume that the utility is nonconstant whenever strict concavity is used.

\end{remark}

\subsection{Relation to earlier work}\label{sec:related}

Our variational bounds~\cite{CCGM26} appeared on 5 August 2026. The lower bound below is their zero-signal, Gaussian-prior specialization, with the independent Gaussian field retained. Our confinement convention differs by a factor of two. In this specialization the adaptive overlap velocity may range over the full interval from zero to the prescribed radius: the Gaussian variances remain nonnegative and the confining curvature stays positive. The proof verifies these facts directly.

OpenAI's perceptron manuscripts~\cite{OpenAISphere26,OpenAIIsing26} were publicly released in early October 2026, soon followed by the preprint~\cite{FuSohn26}.\footnote{The OpenAI manuscripts are dated 24 September 2026; the public release was announced on 6 October at \href{https://openai.com/index/sharing-ai-progress-in-mathematics/}{openai.com}.} These contributions led us to reconsider the upper interpolation at fixed self-overlap. \cite[Theorem~1.4]{FuSohn26} gives a formula for the Gaussian-spin pressure with globally Lipschitz utilities, optimized over overlap paths. In our concave class, Theorem~\ref{thm:main} gives the scalar replica-symmetric value and Theorem~\ref{thm:physical} identifies the physical pair.

Our proof does not use Hamilton--Jacobi comparison theory or invoke the variational formulas of~\cite{OpenAISphere26,OpenAIIsing26,FuSohn26}. We obtain the scalar formula by matching the adaptive lower bound with an upper bound from a constant-velocity interpolation at fixed self-overlap. We use the approximate synchronization estimate of~\cite{Mou21}, together with the cascade comparison of Lemma~\ref{lem:cascade}. Radial localization follows the established constrained-self-overlap strategy of~\cite[Section~2]{PanchenkoVector18}.

The cavity analysis of Barbier, Chen, Panchenko, and S\'aenz~\cite{BarbierRegression} identifies the pressure of a related mismatched regression model under uniqueness of its fixed-point equations. Here pressure regularity and Talagrand's cavity equations identify the value at the physical pair without that assumption and independently of the variational bounds. The hard-constraint spherical volume problem of~\cite{ShcherbinaTirozzi2003} remains distinct from the smooth finite-utility model studied here.

\section{Proofs}\label{sec:proofs}

\subsection{Scalar functions and the variational reduction}\label{sec:scalar}

\begin{lemma}\label{lem:scalar}
For positive $s$, the scalar function in~\eqref{eq:f} satisfies
\begin{align}
 2f_s&=f_{xx}+f_x^2, &|f_x|&\le D, &-D&\le f_{xx}\le0.\label{eq:heat}
\end{align}
If the utility is nonconstant, its smoothed logarithm has strictly negative second derivative. The pattern functional is continuous on the closed overlap domain and satisfies, in its interior,
\begin{align}
 \partial_q\Psi_u(\rho,q)&=-\frac12\E f_x^2, &\partial_\rho\Psi_u(\rho,q)&=\frac12\E(f_{xx}+f_x^2),\label{eq:Psider}\\
  \partial_q^2\Psi_u(\rho,q)&=-\frac12\E f_{xx}^2+\E f_x^2f_{xx}\le0. \label{eq:Psiconcave}
\end{align}
Here the derivatives of $f$ are evaluated at the Gaussian arguments in~\eqref{eq:Psi}. Thus the pattern functional $\Psi_u(\rho,\cdot)$ is nonincreasing and concave in the overlap. Both properties hold strictly for a nonconstant utility.
\end{lemma}

\begin{proof}
The exponential of $f$ is a Gaussian convolution and solves the heat equation, giving the first identity. Let $Y$ have density proportional to
\begin{align*}
 \exp\left\{u(y)-\frac{(y-x)^2}{2s}\right\}.
\end{align*}
Differentiation and integration by parts give
\begin{align}
 f_x&=\E_*u'(Y), &f_{xx}&=\E_*u''(Y)+\Var_*u'(Y) =\frac1s\Cov_*(Y,u'(Y)).\label{eq:covscalar}
\end{align}
The first representation bounds the derivatives from below; the last one is nonpositive since the derivative of the utility is nonincreasing. If the utility is nonconstant and nonpositive on the real line, it is not affine. Its derivative is then nonconstant, and the covariance is strictly negative because the tilted Gaussian density is everywhere positive. Gaussian integration by parts in the outer variable gives \eqref{eq:Psider}. Differentiating its first identity, using the heat equation once more, gives~\eqref{eq:Psiconcave}. These differentiations are valid after Gaussian smoothing, and also directly for positive $s$. Continuity at the boundary follows from the Lipschitz bound and dominated convergence.
\end{proof}

\begin{remark}
Jensen's inequality and the affine tangent bound for the utility give
\begin{align}
 |f(x,s)-u(0)| &\le D|x|+D\sqrt s+\frac{D^2s}{2},\nonumber\\
  u(0)-2D\sqrt\rho &\le \Psi_u(\rho,q)\le0. \label{eq:Psigrowth}
\end{align}
\end{remark}

We introduce one trial potential, used by both bounds:
\begin{align}
 \Phi_u(\rho,q;r,c) &=\frac12\log\frac{2\pi}{c}+\frac{r+h^2}{2c} +\frac{(c-2\kappa)\rho}{2} +\alpha\Psi_u(\rho,q)-\frac r2(\rho-q),\label{eq:Phi}\\
  &\hspace{4cm}\rho,c>0,\quad r\ge0,\quad 0\le q\le\rho. \nonumber
\end{align}
Write $\Phi_{u,N}$ for the same expression with the finite-size pattern density in place of its limit, and put
\begin{align}
 w(\rho)=C_0+\min_{0\le q<\rho}F(\rho,q).\label{eq:w}
\end{align}

\begin{lemma}\label{lem:reduction}
For every positive radius,
\begin{align}
 \inf_{r\ge0,\,c>0}\ \max_{0\le q\le\rho}\Phi_u(\rho,q;r,c) =w(\rho).\label{eq:reduction}
\end{align}
The inner minimum defining $w$ is attained. This function is continuous, tends to negative infinity at both ends of the positive half-line, and attains its maximum.
\end{lemma}

\begin{proof}
The identity is a scalar application of Toland--Singer duality~\cite[Corollary~2.3]{HiriartUrruty86}. Since $-\alpha\Psi_u(\rho,\cdot)$ is convex and nondecreasing, its monotone-conjugate representation, also used in~\cite[SI Appendix~D]{JeanGLM_PNAS}, gives
\begin{align*}
 \alpha\Psi_u(\rho,q) =\inf_{r\ge0}\left\{ \max_{0\le v\le\rho} \left[\alpha\Psi_u(\rho,v)+\frac{rv}{2}\right] -\frac{rq}{2}\right\}, \qquad 0\le q\le\rho.
\end{align*}
Insert this representation in the definition of $w$ and exchange the two infima. With $c=(\rho-q)^{-1}$, the result is
\begin{align*}
 w(\rho) =\inf_{r\ge0,\,c\ge\rho^{-1}}\ \max_{0\le v\le\rho} \Phi_u(\rho,v;r,c).
\end{align*}
Allowing every positive curvature leaves the infimum unchanged, because
\begin{align*}
 \partial_c\Phi_u(\rho,v;r,c) =\frac12\left(\rho-\frac1c-\frac{r+h^2}{c^2}\right)<0, \qquad 0<c<\rho^{-1}.
\end{align*}
This proves~\eqref{eq:reduction}.

By~\eqref{eq:Psigrowth}, $F(\rho,q)$ tends to positive infinity as $q\uparrow\rho$, locally uniformly for positive radii. Its minimum is therefore attained. Writing $q=\rho t$ confines the minimizers, locally in the radius, to a common compact subinterval of $[0,1)$; continuity of $w$ follows. Finally, testing $q=0$ at small radius and $q=\rho-\kappa^{-1}$ at large radius gives
\begin{align*}
 w(\rho)&\le C_0+\frac12\log\rho-\kappa\rho+\frac{h^2\rho}{2}, \\
  w(\rho)&\le C_0-\frac{\kappa\rho}{2}-\frac12 +\frac12\log\kappa^{-1}+\frac{h^2}{2\kappa}, \qquad \rho\ge\kappa^{-1}.
\end{align*}
These bounds prove the remaining claims.
\end{proof}

\subsection{The adaptive lower bound}\label{sec:lower}

We specialize the lower-bound construction of~\cite{CCGM26}, based on adaptive interpolation~\cite{BarbierMacris19}, an evolution of Guerra's interpolation~\cite{Guerra03}. The overlap is allowed to range over the full interval from zero to the chosen radius. Only this enlarged interval is needed below; no constraint on the radius is imposed on the Gibbs measure.

\begin{prop}\label{prop:lower}
For every positive radius, under~\eqref{eq:H},
\begin{align}
 \liminf_{N\to\infty}p_N\ge w(\rho).\label{eq:lower}
\end{align}
\end{prop}

\begin{proof}
Fix the radius. In addition to the original field, take independent standard Gaussian variables $Z$, $v$, and $z$, and an annealed standard Gaussian vector $\xi$ with one coordinate per pattern. Let three nonnegative paths start at zero, and define
\begin{align}
 S_\mu(t) &=\sqrt{\frac{1-t}{N}}Z_\mu\cdot\sigma +\sqrt{q(t)}v_\mu +\sqrt{t\rho-q(t)}\xi_\mu,\nonumber\\
  -\mathcal H_t(\sigma,\xi) &=\sum_{\mu\le M_N}u(S_\mu(t)) +(\sqrt{r(t)}z+h\bg)\cdot\sigma -\left(\kappa+\frac{\delta(t)}2\right)\|\sigma\|^2. \label{eq:lowerH}
\end{align}
The variance constraint is
\begin{align*}
 0\le q(t)\le t\rho.
\end{align*}
Let $p_N^t$ be the pressure obtained by integrating the annealed variables as well as the spins. At the two endpoints,
\begin{align}
 p_N^0&=p_N,\nonumber\\
  p_N^1&=\alpha_N\Psi_u(\rho,q(1)) +\frac12\log\frac{2\pi}{2\kappa+\delta(1)} +\frac{r(1)+h^2}{2(2\kappa+\delta(1))}. \label{eq:lowerend}
\end{align}
For replicas of the joint Gibbs measure, set
\begin{align}
 S_{11}&=\frac1N\sum_\mu(u''+u'^2)(S_\mu), &S_{12}&=\frac1N\sum_\mu u'(S_\mu^1)u'(S_\mu^2). \label{eq:lowerobs}
\end{align}
Gaussian integration by parts, including integration in the annealed variables, gives the sum rule
\begin{align}
 p_N &=\frac12\log\frac{2\pi}{2\kappa+\delta(1)} +\frac{r(1)+h^2}{2(2\kappa+\delta(1))} +\frac{\rho\delta(1)}2\nonumber\\
  &\quad+\alpha_N\Psi_u(\rho,q(1)) -\frac12\int_0^1\dot r(t)(\rho-\dot q(t))\,dt +\Omega_N,\label{eq:sumrule}\\
  \Omega_N &=\frac12\int_0^1\E\la(Q_{11}-\rho) (S_{11}-\dot r+\dot\delta)\ra_t\,dt\nonumber\\
  &\quad-\frac12\int_0^1\E\la(Q_{12}-\dot q) (S_{12}-\dot r)\ra_t\,dt. \label{eq:remainder}
\end{align}
For example, differentiation of the pattern variance carried by $Z$ produces one half of the expectation of
\begin{align*}
 Q_{11}S_{11}-Q_{12}S_{12},
\end{align*}
whereas differentiation of the annealed variance produces only one half of the expectation of $S_{11}$. The field variance and confinement derivatives give the remaining terms in~\eqref{eq:sumrule}.

For every point of this interpolation, Pr\'ekopa's theorem~\cite{Prekopa73} implies
\begin{align}
 0\le\la S_{12}\ra_t, \qquad 0\le\la S_{12}-S_{11}\ra_t\le\alpha_ND. \label{eq:sign}
\end{align}
Indeed, translating the pattern arguments by a deterministic vector preserves joint log-concavity of the integrand. The logarithm of its integral is concave in that vector, and the trace of its Hessian is the difference of the two Gibbs averages in~\eqref{eq:sign}, with the opposite sign. The upper bound follows by dropping the nonnegative variance terms. Also, the replica average of $S_{12}$ is a sum of squares.

For each nonnegative $y$, let $\mathsf q(y)$ maximize
\begin{align*}
 q\longmapsto\alpha_N\Psi_u(\rho,q)-\frac y2(\rho-q), \qquad 0\le q\le\rho.
\end{align*}
For a nonconstant utility, Lemma~\ref{lem:scalar} makes this maximizer unique and continuous in $y$. Choose the paths by
\begin{align}
 \dot r(t)&=\E\la S_{12}\ra_t, &\dot\delta(t)&=\E\la S_{12}-S_{11}\ra_t, &\dot q(t)&=\mathsf q(\dot r(t)).\label{eq:lowerODE}
\end{align}
The velocity field is continuous and bounded. Peano's theorem gives a solution on the whole time interval: it suffices to extend the field by projection onto its admissible domain. The bounds
\begin{align*}
 0\le\dot r\le\alpha_ND^2, \qquad 0\le\dot\delta\le\alpha_ND, \qquad 0\le\dot q\le\rho
\end{align*}
keep the solution in that domain. After Gaussian integration by parts, the pressure derivatives contain no inverse square roots of the variances. The bounded utility derivatives and the moment estimates in Appendix~\ref{app:logconcave} give continuity of these expressions and of the adaptive velocity field up to zero variances. Approximation by positive variances therefore justifies the sum rule along this path.

The joint Gibbs measure remains strongly log-concave. The uniform concentration estimate proved in Appendix~\ref{app:logconcave} gives
\begin{align}
 \E\la(Q_{ab}-\E\la Q_{ab}\ra_t)^2\ra_t\le\frac CN, \qquad ab\in\{11,12\}.\label{eq:lowerconc}
\end{align}
The adaptive velocities center the factors containing the pattern observables in~\eqref{eq:remainder}. For example,
\begin{align*}
 \E\la(Q_{11}-\rho)(S_{11}-\dot r+\dot\delta)\ra_t =\E\la(Q_{11}-\E\la Q_{11}\ra_t) (S_{11}-\E\la S_{11}\ra_t)\ra_t.
\end{align*}
The pattern observables are uniformly bounded. Cauchy--Schwarz therefore makes the remainder of order $N^{-1/2}$.

Concavity of the pattern functional in~\eqref{eq:sumrule}, followed by the maximizing choice of the overlap velocity, gives
\begin{align*}
 &\alpha_N\Psi_u(\rho,q(1)) -\frac12\int_0^1\dot r(t)(\rho-\dot q(t))\,dt \ge\int_0^1\max_{0\le q\le\rho} \left[\alpha_N\Psi_u(\rho,q)-\frac{\dot r(t)}2(\rho-q)\right]dt\\
  &\quad\ge\max_{0\le q\le\rho} \left[\alpha_N\Psi_u(\rho,q)-\frac{r(1)}2(\rho-q)\right].
\end{align*}
Thus the pressure is bounded below, up to the vanishing remainder, by the maximum over the overlap of the trial potential at the terminal field and curvature. These parameters belong to compact intervals, independent of the system size. We can replace the pattern density by its limit, and then enlarge their ranges to obtain
\begin{align*}
 \liminf_{N\to\infty}p_N &\ge\inf_{r\ge0}\ \min_{2\kappa\le c\le2\kappa+\alpha D} \max_{0\le q\le\rho}\Phi_u(\rho,q;r,c) \ge w(\rho).
\end{align*}
The last inequality is Lemma~\ref{lem:reduction}. The constant utility case follows from~\eqref{eq:constant}.
\end{proof}

\subsection{An upper bound at fixed radius}\label{sec:sphere}

We first work with a bounded Lipschitz utility, without assuming concavity. Let $\pi$ be any probability measure on the sphere of squared radius $N\rho$, independent of the patterns, and define
\begin{align}
 p_N^\pi &=\frac1N\E\log\int\exp\left\{ \sum_{\mu\le M_N}u\left(\frac{G_\mu\cdot\sigma}{\sqrt N}\right) \right\}\pi(d\sigma),\nonumber\\
  \Gamma_N^\pi(r) &=\frac1N\E_z\log\int e^{\sqrt r\,z\cdot\sigma}\pi(d\sigma) -\frac{r\rho}{2}.\label{eq:spherepressure}
\end{align}
The scalar pattern functional is still defined by~\eqref{eq:Psi}.

\begin{prop}\label{prop:sphere}
For every bounded Lipschitz utility,
\begin{align}
 p_N^\pi \le\Gamma_N^\pi(r) +\max_{0\le q\le\rho}\left[\frac{rq}{2}+\alpha\Psi_u(\rho,q)\right] +o_N(1).\label{eq:sphereupper}
\end{align}
The error tends to zero uniformly over all reference probability measures and over bounded ranges of the radius and nonnegative field variance $r$.
\end{prop}

We give the cascade comparison used in the proof. Fix an integer $k\ge2$. Take a Ruelle probability cascade with leaves in $\N^{k-1}$ and parameters
\begin{align*}
 \theta_\ell=\ell/k,\qquad 1\le\ell\le k-1, \qquad \theta_0=0,\quad\theta_k=1.
\end{align*}
For leaves $a$ and $a'$, let $L(a,a')$ be one plus the length of their common prefix. Its two-replica law assigns mass $1/k$ to each level. For an ordered vector of nonnegative overlaps, let $\zeta_a(\boldsymbol q)$ be a Gaussian field on the leaves with covariance $q_{L(a,a')}$, independent of the cascade weights $\nu_a$. Put
\begin{align}
 \Psi_{u,k}(\rho,\boldsymbol q) &=\E\log\sum_a\nu_a\E_\xi e^{u(\zeta_a(\boldsymbol q)+\sqrt{\rho-q_k}\,\xi)}, &0&\le q_1\le\cdots\le q_k\le\rho. \label{eq:cascadePsi}
\end{align}

\begin{lemma}\label{lem:cascade}
Fix $\rho>0$ and $k\ge2$. Let $\mathcal G$ be a random probability measure on pairs $(\sigma,a)$ with $\|\sigma\|^2=N\rho$ and $a\in\mathbb N^{k-1}$. Denote its replica averages by $\langle\cdot\rangle$ and set
\begin{align*}
 Q_{bc}=\frac{\sigma^b\cdot\sigma^c}{N}, \qquad L_{bc}=L(a^b,a^c).
\end{align*}
Assume that, after disorder averaging, the array $(L_{bc})_{b,c\ge1}$ has the same law as for independent leaves sampled with the cascade weights $(\nu_a)$.

For every bounded $L_u$-Lipschitz utility, deterministic profile $0\le q_1\le\cdots\le q_k\le\rho$, and independent standard Gaussian vector $g$, one has
\begin{align}
 \left|\E\log\left\langle e^{u(g\cdot\sigma/\sqrt N)}\right\rangle -\Psi_{u,k}(\rho,\boldsymbol q)\right| &\le C_u\,\E\left\langle|Q_{12}-q_{L_{12}}|\right\rangle, \label{eq:fresh}
\end{align}
where $C_u=\frac12L_u^2e^{2\osc(u)}$ and $\osc(u)=\sup u-\inf u$. Moreover,
\begin{align}
 \Psi_{u,k}(\rho,\boldsymbol q)&\le\Psi_u(\rho,\bar q), \qquad \bar q=\frac1k\sum_{\ell=1}^kq_\ell. \label{eq:flatten}
\end{align}
Neither inequality requires concavity of the utility.
\end{lemma}

\begin{proof}
Assume first that $u$ is smooth with bounded derivatives. A mollification argument at the end removes this extra regularity.

Sample $n$ replicas $(\sigma^b,a^b)$ from $\mathcal G$. Independently of $\mathcal G$ and the replicas, take mutually independent Gaussian objects $g$, $\zeta(\boldsymbol q)$ and $\xi_1,\ldots,\xi_n$, where $g$ is a standard Gaussian vector and the $\xi_b$ are standard Gaussian variables. Set
\begin{align*}
 V_b&=g\cdot\sigma^b/\sqrt N, &V'_b&=\zeta_{a^b}(\boldsymbol q)+\sqrt{\rho-q_k}\,\xi_b.
\end{align*}
Conditionally on the replicas, these are independent centered Gaussian vectors with covariances
\begin{align*}
 \E[V_bV_c\mid\text{replicas}]&=Q_{bc},\\
  \E[V'_bV'_c\mid\text{replicas}] &=q_{L_{bc}}+(\rho-q_k)\delta_{bc}.
\end{align*}
Both diagonal variances equal $\rho$.

Define
\begin{align*}
 \varphi_n(y)&=\log\left(\frac1n\sum_{b=1}^n e^{u(y_b)}\right), &\omega_b(y)&=\frac{e^{u(y_b)}}{\sum_{d=1}^n e^{u(y_d)}}.
\end{align*}
For $b\ne c$,
\begin{align*}
 \partial_b\partial_c\varphi_n(y) &=-\omega_b(y)\omega_c(y)u'(y_b)u'(y_c),\\
  \omega_b(y)&\le\frac{e^{\osc(u)}}n, &|\partial_b\partial_c\varphi_n(y)| &\le\frac{L_u^2e^{2\osc(u)}}{n^2}.
\end{align*}
Interpolate with $V(t)=\sqrt t\,V+\sqrt{1-t}\,V'$. Gaussian integration by parts, first conditionally on the replicas and then averaged, gives
\begin{align*}
 \frac d{dt}\E\langle\varphi_n(V(t))\rangle =\frac12\sum_{b\ne c}\E\left\langle (Q_{bc}-q_{L_{bc}}) \partial_b\partial_c\varphi_n(V(t))\right\rangle.
\end{align*}
The diagonal terms vanish because the diagonal covariances agree. Integrating and using replica exchangeability yields
\begin{align*}
 \left|\E\langle\varphi_n(V)\rangle -\E\langle\varphi_n(V')\rangle\right| &\le\frac{L_u^2e^{2\osc(u)}}{2n^2} \sum_{b\ne c}\E\langle|Q_{bc}-q_{L_{bc}}|\rangle\\
  &\le C_u\,\E\langle|Q_{12}-q_{L_{12}}|\rangle.
\end{align*}

Conditionally on $\mathcal G$ and $g$, the variables $e^{u(V_b)}$ are independent with common mean $\langle e^{u(g\cdot\sigma/\sqrt N)}\rangle$. The conditional law of large numbers therefore gives
\begin{align*}
 \varphi_n(V)\longrightarrow \log\langle e^{u(g\cdot\sigma/\sqrt N)}\rangle \qquad\text{almost surely}.
\end{align*}
Since $\inf u\le\varphi_n\le\sup u$, bounded convergence gives convergence of the expectations as well.

After averaging over the fresh Gaussian variables, $\varphi_n(V')$ depends on the replicas only through $(L_{bc})_{b,c\le n}$. The assumed tree-array law thus allows us to replace their leaves by independent samples from $(\nu_a)$. Conditionally on these weights and $\zeta(\boldsymbol q)$, the resulting exponentials are independent with common mean
\begin{align*}
 \sum_a\nu_a\E_\xi e^{u(\zeta_a(\boldsymbol q)+\sqrt{\rho-q_k}\,\xi)}.
\end{align*}
The same law of large numbers and bounded convergence consequently give
\begin{align*}
 \lim_{n\to\infty}\E\langle\varphi_n(V')\rangle =\E\log\sum_a\nu_a\E_\xi e^{u(\zeta_a(\boldsymbol q)+\sqrt{\rho-q_k}\,\xi)} =\Psi_{u,k}(\rho,\boldsymbol q).
\end{align*}
Passing to the limit in the comparison proves~\eqref{eq:fresh}.

For~\eqref{eq:flatten}, put $q_0=0$, $q_{k+1}=\rho$ and $d_\ell=q_{\ell+1}-q_\ell$. Recall that $\theta_\ell=\ell/k$. The cascade recursion gives $\Psi_{u,k}(\rho,\boldsymbol q)=f_0(0)$, where
\begin{align}
 f_{k+1}(y)&=u(y),\nonumber\\
  f_\ell(y)&=\frac1{\theta_\ell}\log\E e^{\theta_\ell f_{\ell+1}(y+\sqrt{d_\ell}\,\xi)}, \qquad 1\le\ell\le k,\nonumber\\
  f_0(y)&=\E f_1(y+\sqrt{d_0}\,\xi). \label{eq:recursion}
\end{align}
Here $\xi$ is standard Gaussian.

To describe the derivatives of this recursion, start a Markov chain at $Y_0=0$. Given $Y_\ell=y$, sample $z$ with probability measure
\begin{align*}
 e^{\theta_\ell[ f_{\ell+1}(y+\sqrt{d_\ell}\,z)-f_\ell(y)]}\,\gamma(dz), \qquad Y_{\ell+1}=y+\sqrt{d_\ell}\,z, \qquad 0\le\ell\le k,
\end{align*}
where $\gamma$ is standard Gaussian measure. These measures are normalized by~\eqref{eq:recursion}; at $\ell=0$ the exponential factor is one. Denote expectation for this chain by $\mathbf E_{\boldsymbol q}$. Differentiating~\eqref{eq:recursion} in $y$ gives
\begin{align*}
 f_\ell'(Y_\ell) =\mathbf E_{\boldsymbol q}\left[ f_{\ell+1}'(Y_{\ell+1})\mid Y_0,\ldots,Y_\ell\right].
\end{align*}
Thus $U_\ell=f_\ell'(Y_\ell)$ is a martingale bounded by $L_u$. Conditional Jensen's inequality implies
\begin{align*}
 0\le\mathbf E_{\boldsymbol q} U_1^2\le\cdots \le\mathbf E_{\boldsymbol q} U_k^2\le L_u^2.
\end{align*}

Take first all variance increments positive. For a single step of the recursion, with the following function held fixed, Gaussian differentiation gives
\begin{align*}
 \partial_{d_\ell}f_\ell(y) &=\frac12\mathbf E_{\boldsymbol q}\left[ f_{\ell+1}''(Y_{\ell+1}) +\theta_\ell f_{\ell+1}'(Y_{\ell+1})^2 \,\middle|\,Y_\ell=y\right] =\frac12\left[f_\ell''(y) +\theta_\ell f_\ell'(y)^2\right].
\end{align*}
A variation of a function at one stage is averaged through the preceding stages by their tilted transition probabilities. Increasing $q_\ell$ increases $d_{\ell-1}$ and decreases $d_\ell$, so the two contributions to the derivative are explicitly
\begin{align}
 \partial_{q_\ell}\Psi_{u,k}(\rho,\boldsymbol q) &=\frac12\mathbf E_{\boldsymbol q} [f_\ell''(Y_\ell)+\theta_{\ell-1}U_\ell^2] -\frac12\mathbf E_{\boldsymbol q} [f_\ell''(Y_\ell)+\theta_\ell U_\ell^2]\nonumber\\
  &=-\frac1{2k}\mathbf E_{\boldsymbol q} U_\ell^2. \label{eq:orderedgradient}
\end{align}
The identities extend to zero increments by continuity of the finite Gaussian recursion.
The ordered-gradient relation \eqref{eq:orderedgradient} is an equivalent finite-depth formulation of the property established in~\cite{ChenMourratPerceptron26}.

Set $\boldsymbol q(\lambda)=\bar q\ind+\lambda(\boldsymbol q-\bar q\ind)$ and write $b_\ell(\lambda)=\mathbf E_{\boldsymbol q(\lambda)}U_\ell^2$. For each $\lambda$, these numbers are nondecreasing in $\ell$. Since the $q_\ell$ are also nondecreasing,
\begin{align*}
 \frac d{d\lambda}\Psi_{u,k}(\rho,\boldsymbol q(\lambda)) &=-\frac1{2k}\sum_\ell b_\ell(\lambda)(q_\ell-\bar q)\\
  &=-\frac1{4k^2}\sum_{\ell,j} [b_\ell(\lambda)-b_j(\lambda)](q_\ell-q_j) \le0.
\end{align*}
At the constant profile all leaf fields coincide, and hence
\begin{align*}
 \Psi_{u,k}(\rho,\bar q\ind) =\E_z\log\E_\xi e^{u(\sqrt{\bar q}\,z+\sqrt{\rho-\bar q}\,\xi)} =\Psi_u(\rho,\bar q).
\end{align*}
Integration in $\lambda$ proves~\eqref{eq:flatten}.

Finally, mollification approximates every bounded Lipschitz utility uniformly by smooth utilities without increasing its Lipschitz constant or oscillation. Each logarithmic integral above changes by at most the uniform change in the utility. Both inequalities therefore pass to the limit.
\end{proof}

\begin{proof}[Proof of Proposition~\ref{prop:sphere}]
Fix $k\ge2$ and $\eta>0$. Choose the perturbation $\mathcal V_{N,x}$ from Appendix~\ref{app:GG}, with $J=J(k,\eta)$ fixed before taking the system-size limit, and let $x$ range over $D_J=[1/2,3/2]^J$, which has volume one. For each $t\in[0,1]$, let $\mathsf M_t$ be Poisson with mean $M_N(1-t)$. Take the pattern rows $G_\mu$, a standard Gaussian vector $z$, the cascade weights and the perturbation independently. Define
\begin{align}
 X_N(t,x)&=\log\sum_a\nu_a\int\exp\Bigg\{ \sum_{\mu\le\mathsf M_t} u\left(\frac{G_\mu\cdot\sigma}{\sqrt N}\right) +\sqrt{tr}\,z\cdot\sigma-\frac{Ntr\rho}{2} +\mathcal V_{N,x}(\sigma,a)\Bigg\}\pi(d\sigma), \nonumber\\
  p_N^{\pi,t}(x)&=\frac1N\E X_N(t,x). \label{eq:sphereinterpolation}
\end{align}
The bracket $\langle\cdot\rangle_{t,x}$ denotes the normalized average with the weights in~\eqref{eq:sphereinterpolation}, including independent replicas when needed.

Appendix~\ref{app:GG} proves that removing the perturbation changes the pressure by at most $\varepsilon_N\to0$, uniformly in $t,x$. The same appendix shows that the leaf-level array under this Gibbs measure has the cascade law after disorder averaging, and that the conditional overlap means are ordered. In particular, $\E\langle\ind_{\{L_{12}=\ell\}}\rangle_{t,x}=1/k$. The deterministic conditional overlap means therefore satisfy
\begin{align}
 q_\ell(t,x) &=k\E\langle Q_{12}\ind_{\{L_{12}=\ell\}}\rangle_{t,x}, &0&\le q_1(t,x)\le\cdots\le q_k(t,x)\le\rho, \label{eq:means}\\
  \bar q(t,x) &=\frac1k\sum_{\ell=1}^k q_\ell(t,x) =\E\langle Q_{12}\rangle_{t,x}. \nonumber
\end{align}
For the chosen $J$, the same appendix gives measurable exceptional sets $B_N(t)\subset D_J$ such that
\begin{align*}
 \delta_N:=\sup_{t\in[0,1]}|B_N(t)|\longrightarrow0,
\end{align*}
and, for $x\notin B_N(t)$,
\begin{align}
 \E\left\langle \bigl(Q_{12}-q_{L_{12}}(t,x)\bigr)^2 \right\rangle_{t,x} \le\rho^2\left(\frac{12}{k}+\eta k^3\right). \label{eq:sync}
\end{align}
All these estimates are uniform over the reference measures and bounded parameter ranges in the proposition. The sets $B_N(t)$ are constructed in Appendix~\ref{app:GG} by applying Markov's inequality to the amplitude-averaged Ghirlanda--Guerra defects.

We next compute the interpolation derivative. For a Poisson variable $K_\lambda$ of mean $\lambda$, the add-one identity reads
\begin{align*}
 \frac d{d\lambda}\E F(K_\lambda) =\E\bigl[F(K_\lambda+1)-F(K_\lambda)\bigr].
\end{align*}
Adding a fresh pattern $g$, independent of the entire Gibbs measure, multiplies the partition function by $\langle e^{u(g\cdot\sigma/\sqrt N)}\rangle_{t,x}$. Since the pattern intensity decreases at rate $M_N$, its contribution to $\partial_tp_N^{\pi,t}$ is $-\alpha_N\mathcal D_N(t,x)$, where
\begin{align*}
 \mathcal D_N(t,x) =\E\log\left\langle e^{u(g\cdot\sigma/\sqrt N)}\right\rangle_{t,x}.
\end{align*}
For $0<t<1$, Gaussian integration by parts in $z$ gives the field contribution
\begin{align*}
 \frac{\sqrt r}{2N\sqrt t}\, \E\langle z\cdot\sigma\rangle_{t,x}-\frac{r\rho}{2} &=\frac r2\E\langle Q_{11}-Q_{12}\rangle_{t,x} -\frac{r\rho}{2}\\
  &=-\frac r2\bar q(t,x),
\end{align*}
because $Q_{11}=\rho$ on the support of $\pi$. Consequently,
\begin{align}
 \partial_tp_N^{\pi,t}(x) =-\alpha_N\mathcal D_N(t,x)-\frac r2\bar q(t,x). \label{eq:spherederivative}
\end{align}
The right-hand side is bounded, so this identity can be integrated between the endpoints.

Without the perturbation, the integrand is independent of the leaf label and $\sum_a\nu_a=1$. At $t=0$ we therefore obtain the Poissonized pressure $p_N^{\pi,\mathrm{Pois}}$, while at $t=1$ there are no patterns and the pressure is $\Gamma_N^\pi(r)$. The perturbation estimate gives
\begin{align*}
 |p_N^{\pi,0}(x)-p_N^{\pi,\mathrm{Pois}}|&\le\varepsilon_N, & |p_N^{\pi,1}(x)-\Gamma_N^\pi(r)|&\le\varepsilon_N.
\end{align*}
Integrating~\eqref{eq:spherederivative} and then averaging over $x$ thus yields
\begin{align}
 p_N^{\pi,\mathrm{Pois}} \le\Gamma_N^\pi(r) +\int_0^1\!\int_{D_J} \left[\alpha_N\mathcal D_N(t,x) +\frac r2\bar q(t,x)\right]dx\,dt +2\varepsilon_N. \label{eq:spheresum}
\end{align}

For $x\notin B_N(t)$, apply Lemma~\ref{lem:cascade} with the deterministic profile $\boldsymbol q=\boldsymbol q(t,x)$. Its comparison estimate, Cauchy--Schwarz and~\eqref{eq:sync}, followed by its flattening inequality, give
\begin{align*}
 \mathcal D_N(t,x) &\le\Psi_{u,k}(\rho,\boldsymbol q(t,x)) +C_u\rho\sqrt{12/k+\eta k^3}\\
  &\le\Psi_u(\rho,\bar q(t,x)) +C_u\rho\sqrt{12/k+\eta k^3}.
\end{align*}
Since $0\le\bar q(t,x)\le\rho$, the scalar term is bounded by the maximum over $q\in[0,\rho]$. On the exceptional set, use
\begin{align*}
 |\mathcal D_N(t,x)|\le\|u\|_\infty, \qquad |\Psi_u(\rho,q)|\le\|u\|_\infty, \qquad 0\le\bar q(t,x)\le\rho.
\end{align*}
Both the integrand and its scalar comparison are therefore uniformly bounded. The exceptional sets contribute at most $C\delta_N$, and~\eqref{eq:spheresum} becomes
\begin{align*}
 p_N^{\pi,\mathrm{Pois}} \le\Gamma_N^\pi(r) &+\max_{0\le q\le\rho} \left[\alpha_N\Psi_u(\rho,q)+\frac{rq}{2}\right] +\alpha_N C_u\rho\sqrt{12/k+\eta k^3} +2\varepsilon_N+C\delta_N.
\end{align*}

To return to a deterministic number of patterns, use the same infinite sequence of Gaussian rows for the two models. Each additional row changes the logarithm of the partition function by at most $\|u\|_\infty$. Since $\mathsf M_0$ has mean and variance $M_N$,
\begin{align*}
 |p_N^{\pi,\mathrm{Pois}}-p_N^\pi| \le\frac{\|u\|_\infty}{N}\E|\mathsf M_0-M_N| \le\|u\|_\infty\sqrt{\frac{\alpha_N}{N}}.
\end{align*}
Replacing $\alpha_N$ by $\alpha$ in the scalar maximum costs at most $\|u\|_\infty|\alpha_N-\alpha|$. Hence, for fixed $k,\eta$ and $J$,
\begin{align*}
 \limsup_{N\to\infty}\Bigg[ p_N^\pi-\Gamma_N^\pi(r) -\max_{0\le q\le\rho} \left[\alpha\Psi_u(\rho,q)+\frac{rq}{2}\right] \Bigg] \le\alpha C_u\rho\sqrt{12/k+\eta k^3}.
\end{align*}
First let $\eta\downarrow0$ at fixed $k$, and then let $k\to\infty$. The right-hand side vanishes, proving the claimed bound. The estimates above are uniform over $\pi$ and the bounded radius and field ranges, so the resulting error has the stated uniformity.
\end{proof}

\begin{remark}
Amplitude averaging can be replaced by a deterministic selection, as in~\cite[Lemma~3.3]{Pan13}. Fix $k,\eta,J$ as above. Fubini's theorem gives
\begin{align*}
 \int_{D_J}\int_0^1 \ind_{\{x\in B_N(t)\}}\,dt\,dx =\int_0^1|B_N(t)|\,dt \le\delta_N.
\end{align*}
Since $D_J$ has volume one, there exists a deterministic $x_N\in D_J$ such that
\begin{align*}
 |T_N|\le\delta_N, \qquad T_N=\{t\in[0,1]:x_N\in B_N(t)\}.
\end{align*}
For this choice, synchronization holds at every time outside $T_N$. At the remaining times, use $|Q_{12}-q_{L_{12}}(t,x_N)|\le2\rho$. Consequently,
\begin{align*}
 \int_0^1\E\left\langle \bigl(Q_{12}-q_{L_{12}}(t,x_N)\bigr)^2 \right\rangle_{t,x_N}\,dt \le\rho^2\left(\frac{12}{k}+\eta k^3+4\delta_N\right).
\end{align*}
Lemma~\ref{lem:cascade} and Cauchy--Schwarz in time therefore give the same vanishing integrated replacement error. Keeping $x_N$ fixed throughout the interpolation preserves the derivative identity~\eqref{eq:spherederivative}, and the endpoint perturbation errors remain uniform. Thus the proof can be carried out at $x=x_N$ without averaging over the amplitudes. The selection may depend on the reference measure and trial parameters; the error bounds remain uniform.
\end{remark}

\subsection{Radial localization and the pressure formula}
\label{sec:radial}

We now pass from the spherical upper bound to the original model, in which the self-overlap is not fixed. We divide the spin space into thin radial shells, apply Proposition~\ref{prop:sphere} after radial projection, and control the contributions from very small and very large radii.

\begin{prop}\label{prop:upper}
Under~\eqref{eq:H}, for every $0<a<b<\infty$,
\begin{align}
 \limsup_{N\to\infty}\frac1N\E\log \int_{\{a\le\|\sigma\|^2/N\le b\}} e^{-H_N(\sigma)}\,d\sigma \le\sup_{\rho\in[a,b]}w(\rho). \label{eq:annulus}
\end{align}
Consequently,
\begin{align}
 \limsup_{N\to\infty}p_N \le\max_{\rho>0}w(\rho). \label{eq:upper}
\end{align}
\end{prop}

\begin{proof}
Fix $0<a<b<\infty$, and write $Z_A(v)$ for the partition function restricted to a set $A$, with utility $v$. Set $u_B=\max\{u,-B\}$. This utility is bounded and $D$-Lipschitz, and $Z_A(u)\le Z_A(u_B)$. Define
\begin{align*}
 \Psi_{u_B}(\rho,q) =\E_z\log\E_\xi e^{u_B(\sqrt q\,z+\sqrt{\rho-q}\,\xi)}.
\end{align*}
As $B\to\infty$, the truncations $u_B$ decrease pointwise to $u$. Consequently, for every fixed $0\le q\le\rho$,
\begin{align*}
 \Psi_{u_B}(\rho,q)\downarrow\Psi_u(\rho,q).
\end{align*}
These functionals are continuous on the compact triangle $0\le q\le\rho\le b$, so Dini's theorem gives the uniform convergence
\begin{align}
 \epsilon_B:= \sup_{0\le q\le\rho\le b} \bigl(\Psi_{u_B}(\rho,q)-\Psi_u(\rho,q)\bigr) \longrightarrow0. \label{eq:truncation}
\end{align}

Consider a shell $A$ contained in the annulus, with $|\|\sigma\|^2/N-\rho|\le d$ for some $\rho\in[a,b]$. Let $T\sigma=\sqrt{N\rho}\,\sigma/\|\sigma\|$ be the radial projection onto the sphere of radius $\sqrt{N\rho}$. Then, for every $\sigma\in A$,
\begin{align*}
 \|\sigma-T\sigma\|&\le\sqrt{Nd},\\
  \frac1N\left| \sum_{\mu=1}^{M_N} \left[ u_B\left(\frac{G_\mu\cdot\sigma}{\sqrt N}\right) -u_B\left(\frac{G_\mu\cdot T\sigma}{\sqrt N}\right) \right]\right| &\le D\sqrt{\alpha_N}\, \frac{\|G\|_{\mathrm{op}}}{\sqrt N}\sqrt d.
\end{align*}
The Gaussian matrix norm bound $\E\|G\|_{\mathrm{op}}\le\sqrt N+\sqrt{M_N}$ therefore makes the projection error in the expected pressure at most $C\sqrt d$.

Define a reference measure $\pi_A$ on the sphere of radius $\sqrt{N\rho}$ by
\begin{align*}
 \int F(\tau)\,\pi_A(d\tau) &=\frac1{w_A(\bg)} \int_A F(T\sigma) e^{h\bg\cdot\sigma-\kappa\|\sigma\|^2}\,d\sigma
\end{align*}
where
\begin{align}
 w_A(\bg) &=\int_A e^{h\bg\cdot\sigma-\kappa\|\sigma\|^2}\,d\sigma.
\end{align}
Conditionally on $\bg$, $\pi_A$ is independent of the patterns. Proposition~\ref{prop:sphere}, applied to $u_B$, gives for every $r\ge0$
\begin{align*}
 \frac1N\E\log Z_A(u_B) \le& \E_{\bg} \frac1N\log w_A(\bg) +\E_{\bg}\Gamma_N^{\pi_A}(r) +\max_{0\le q\le\rho} \left[\alpha\Psi_{u_B}(\rho,q)+\frac{rq}{2}\right] +C\sqrt d+o_N(1).
\end{align*}
For fixed $B$, the error is uniform over the shells and bounded ranges of $\rho,r$.

The one-body term can be bounded directly. In fact, for any $c>0$, on $A$,
\begin{align*}
 \sqrt r\,z\cdot T\sigma &\le\sqrt r\,z\cdot\sigma+\sqrt{rNd}\,\|z\|.
\end{align*}
Furthermore, on the shell, $|\|\sigma\|^2-N\rho|\le Nd$. Hence
\begin{align*}
 -\kappa\|\sigma\|^2 &=-\frac c2\|\sigma\|^2 +\frac N2(c-2\kappa)\rho +\frac{c-2\kappa}{2}\bigl(\|\sigma\|^2-N\rho\bigr)\\
  &\le-\frac c2\|\sigma\|^2 +\frac N2\left[(c-2\kappa)\rho+|c-2\kappa|d\right].
\end{align*}
The absolute value accounts for either sign of $c-2\kappa$. We introduce the free curvature $c>0$ to optimize the Gaussian bound obtained after removing the shell restriction. The compensating term retains the shell radius, with an error vanishing as $d\downarrow0$.

Using the definition of $\pi_A$, extending the resulting integral to $\mathbb R^N$, and completing the square yields
\begin{align}
 \E_{\bg}\left[\frac1N\log w_A+\Gamma_N^{\pi_A}(r)\right] &=\frac1N\E_{\bg,z}\log\int_A e^{h\bg\cdot\sigma-\kappa\|\sigma\|^2 +\sqrt r\,z\cdot T\sigma}\,d\sigma -\frac{r\rho}{2}\nonumber\\
  &\le\frac12\log\frac{2\pi}{c} +\frac{r+h^2}{2c} +\frac{(c-2\kappa)\rho}{2}-\frac{r\rho}{2} +\frac{|c-2\kappa|d}{2}+\sqrt{rd}. \label{eq:shellendpoint}
\end{align}
Here we used $\E\|z\|\le\sqrt N$ and $\E\|h\bg+\sqrt r\,z\|^2=N(h^2+r)$. Combining this with~\eqref{eq:truncation} gives
\begin{align*}
 \frac1N\E\log Z_A(u) \le& \max_{0\le q\le\rho}\Phi_u(\rho,q;r,c) +\alpha\epsilon_B +\frac{|c-2\kappa|d}{2}+\sqrt{rd} +C\sqrt d+o_N(1).
\end{align*}

We can optimize the trial parameters uniformly over $\rho\in[a,b]$. Indeed, \eqref{eq:Psider} gives $-2\alpha\partial_q\Psi_u(\rho,q)\le\alpha D^2$. If $r>\alpha D^2$, the maximum over $q$ is attained at $q=\rho$, and reducing $r$ to $\alpha D^2$ decreases its value. For fixed $r$, the minimizing curvature satisfies $\rho c^2=c+r+h^2$. Thus the infimum in Lemma~\ref{lem:reduction} can be restricted to
\begin{align*}
 0\le r\le\alpha D^2, \qquad b^{-1}\le c\le a^{-1}+\alpha D^2+h^2.
\end{align*}
On this compact set the shell errors are bounded by $C\sqrt d$ for $d\le1$. Lemma~\ref{lem:reduction} therefore gives
\begin{align}
 \frac1N\E\log Z_A(u) \le w(\rho)+\alpha\epsilon_B+C\sqrt d+o_N(1). \label{eq:shellbound}
\end{align}

Partition the annulus into finitely many shells $A_1,\ldots,A_K$ of this width, with centers $\rho_j\in[a,b]$. To combine their bounds, Gaussian Poincar\'e gives
\begin{align*}
 \Var(\log Z_A(u)) \le b\bigl(D^2M_N+h^2N\bigr)
\end{align*}
for every set $A$ contained in the annulus: the squared gradients in the pattern matrix and external field are bounded respectively by $D^2M_Nb$ and $h^2Nb$. Consequently,
\begin{align*}
 \E\log\sum_{j=1}^K Z_{A_j}(u) &\le\log K+\E\max_j\log Z_{A_j}(u)\\
  &\le\log K+\max_j\E\log Z_{A_j}(u) +\sum_{j=1}^K\sqrt{\Var(\log Z_{A_j}(u))}.
\end{align*}
For a fixed partition, the last sum is $O(\sqrt N)$. Using~\eqref{eq:shellbound}, first let $N\to\infty$ with $B,d$ fixed, then let $B\to\infty$ and $d\downarrow0$. This proves~\eqref{eq:annulus}.

It remains to remove the restriction on the radius. Decompose
\begin{align*}
 Z_N=Z_<+Z_{\mathrm{mid}}+Z_>,
\end{align*}
where the three integrals correspond to squared radii per spin in $[0,a)$, $[a,b]$ and $(b,\infty)$, respectively.

On the small ball, the pattern factor is at most one because $u\le0$. Dropping the nonpositive confinement term and using $h\bg\cdot\sigma\le h\|\bg\|\sqrt{Na}$ gives
\begin{align*}
 \log Z_< \le Y_a:= \log\operatorname{Vol}\{\|\sigma\|^2\le Na\} +h\|\bg\|\sqrt{Na}.
\end{align*}
For the large-radius contribution, Young's inequality gives
\begin{align*}
 -\kappa\|\sigma\|^2+h\bg\cdot\sigma &\le-\frac{\kappa}{2}\|\sigma\|^2 +\frac{h^2}{2\kappa}\|\bg\|^2 \le-\frac{\kappa Nb}{4}-\frac{\kappa}{4}\|\sigma\|^2 +\frac{h^2}{2\kappa}\|\bg\|^2, \qquad \|\sigma\|^2\ge Nb.
\end{align*}
Again discarding the pattern factor and extending the remaining Gaussian integral to $\mathbb R^N$, we obtain
\begin{align*}
 \log Z_> \le Y_b:= \frac{h^2}{2\kappa}\|\bg\|^2 -\frac{N\kappa b}{4} +\frac N2\log\frac{4\pi}{\kappa}.
\end{align*}

Set $Y_{\mathrm{mid}}=\log Z_{\mathrm{mid}}$. The decomposition therefore implies
\begin{align*}
 \log Z_N \le\log3+\max\{Y_a,Y_{\mathrm{mid}},Y_b\}.
\end{align*}
For fixed $a,b$, all three variables have variance $O(N)$: for the annulus this follows from the preceding Poincar\'e estimate, while the two upper bounds depend only on $\|\bg\|$ and $\|\bg\|^2$. The elementary inequality
\begin{align*}
 \E\max_jY_j \le\max_j\E Y_j+\sum_j\sqrt{\Var(Y_j)}
\end{align*}
then allows us to replace the expected maximum by the maximum of expectations at a cost $O(N^{-1/2})$ per spin.

Stirling's formula for the ball volume and the Gaussian norm moments give
\begin{align*}
 \frac1N\E Y_a &\longrightarrow C_0+\frac12\log a+h\sqrt a,\\
  \frac1N\E Y_b &=\frac{h^2}{2\kappa}-\frac{\kappa b}{4} +\frac12\log\frac{4\pi}{\kappa}.
\end{align*}
Combining these limits with the annulus bound~\eqref{eq:annulus} yields
\begin{align*}
 \limsup_{N\to\infty}p_N \le\max\Bigg\{ &\sup_{\rho\in[a,b]}w(\rho),\ C_0+\frac12\log a+h\sqrt a, \frac{h^2}{2\kappa}-\frac{\kappa b}{4} +\frac12\log\frac{4\pi}{\kappa} \Bigg\}.
\end{align*}
The annulus term is at most $\max_{\rho>0}w(\rho)$. After taking the system-size limit, choose $a$ sufficiently small and $b$ sufficiently large that both remaining terms lie below this value. This proves~\eqref{eq:upper}.
\end{proof}

\begin{proof}[Proof of Theorem~\ref{thm:main}]
Propositions~\ref{prop:lower} and~\ref{prop:upper} give
\begin{align*}
 \sup_{\rho>0}w(\rho) \le\liminf_{N\to\infty}p_N \le\limsup_{N\to\infty}p_N \le\max_{\rho>0}w(\rho).
\end{align*}
Lemma~\ref{lem:reduction} gives attainment, and the definition of $w$ identifies the common value with~\eqref{eq:main}.
\end{proof}

\subsection{The physical pair}\label{sec:physical}

We write $p_N=p_N(\kappa,h)$ and allow $h\in\mathbb R$. The pressure is even in $h$, by the symmetry of the Gaussian external field. Recall that
\begin{align*}
 \rho_N=\frac1N\E\langle\|\sigma\|^2\rangle, \qquad q_N=\frac1N\E\|\langle\sigma\rangle\|^2.
\end{align*}
We first identify the pressure at this pair using regularity and the cavity equations. The variational formula will then give convergence of the pair and identify its role in the optimization.

\begin{lemma}\label{lem:regular}
The pressures $p_N(\kappa,h)$ are jointly convex, with locally bounded and locally Lipschitz gradients, uniformly in $N$. More precisely,
\begin{align}
 \partial_\kappa p_N&=-\rho_N, &\partial_hp_N&=h(\rho_N-q_N), \label{eq:gradient}\\
  0\le\partial_\kappa^2p_N&\le\frac{2\rho_N}{\kappa}, &0\le\partial_h^2p_N&\le\frac1{2\kappa}, \label{eq:Hessian}\\
  \rho_N&\le\frac1\kappa+ \frac{\alpha_Nu'(0)^2+h^2}{2\kappa^2}. \label{eq:rhobound}
\end{align}
Moreover, consider two utilities $u_0,u_1$ satisfying common bounds in~\eqref{eq:H}, and two field amplitudes $h_0,h_1$, at the same confinement. Their physical pairs satisfy
\begin{align}
 |\rho_N^{(1)}-\rho_N^{(0)}| +|q_N^{(1)}-q_N^{(0)}| \le C\left( |h_1-h_0|+\|u_1'-u_0'\|_\infty\right), \label{eq:pairstability}
\end{align}
where $C$ is uniform in $N$ on compact parameter sets with confinement bounded away from zero.
\end{lemma}

\begin{proof}
For fixed disorder, the exponent is affine in $(\kappa,h)$. The Hessian of its logarithmic integral is the covariance matrix of $-\|\sigma\|^2$ and $\bg\cdot\sigma$, so it is positive semidefinite. This proves joint convexity. Differentiation gives the confinement derivative, while Gaussian integration by parts in the field gives
\begin{align*}
 \partial_hp_N =\frac1N\sum_i\E g_i\langle\sigma_i\rangle =\frac hN\sum_i\E \left(\langle\sigma_i^2\rangle-\langle\sigma_i\rangle^2\right).
\end{align*}
This proves~\eqref{eq:gradient}.

The potential $H_N$ has Hessian at least $2\kappa I$. Brascamp--Lieb~\cite{BrascampLieb1976} therefore gives
\begin{align*}
 \Var_{\langle\cdot\rangle}(\|\sigma\|^2) &\le\frac{2}{\kappa}\langle\|\sigma\|^2\rangle,\\
  \Var_{\langle\cdot\rangle}(\bg\cdot\sigma) &\le\frac{\|\bg\|^2}{2\kappa}.
\end{align*}
Dividing by $N$ and averaging proves~\eqref{eq:Hessian}.

To bound the radius, let $\sigma_0$ be the unique minimizer of $H_N$. Strong convexity gives
\begin{align*}
 \|\sigma_0\|\le\frac{\|\nabla H_N(0)\|}{2\kappa}.
\end{align*}
Integration by parts and strong convexity also give
\begin{align*}
 N =\left\langle(\sigma-\sigma_0)\cdot\nabla H_N(\sigma)\right\rangle \ge2\kappa\langle\|\sigma-\sigma_0\|^2\rangle.
\end{align*}
Using $\|\sigma\|^2\le 2\|\sigma-\sigma_0\|^2+2\|\sigma_0\|^2$ and
\begin{align*}
 \frac1N\E\|\nabla H_N(0)\|^2 =\alpha_Nu'(0)^2+h^2
\end{align*}
proves~\eqref{eq:rhobound}.

To prove the uniform local Lipschitz continuity of the gradient asserted in the lemma, use positive semidefiniteness of the Hessian and~\eqref{eq:Hessian}:
\begin{align*}
 \|\nabla^2p_N\|_{\mathrm{op}} \le\operatorname{Tr}\nabla^2p_N \le\frac{2\rho_N}{\kappa}+\frac1{2\kappa}.
\end{align*}
By~\eqref{eq:rhobound}, the right-hand side is bounded uniformly in $N$ on compact parameter rectangles with $\kappa>0$. Integrating the Hessian along line segments gives the claimed uniform local Lipschitz bound on $\nabla p_N$.

For~\eqref{eq:pairstability}, use the same disorder $(G,\bg)$ for the two models and define
\begin{align*}
 H_N^{(j)}(\sigma) &=\kappa\|\sigma\|^2-h_j\bg\cdot\sigma -\sum_{\mu=1}^{M_N} u_j\left(\frac{G_\mu\cdot\sigma}{\sqrt N}\right), \qquad j=0,1,\\
  H_{N,\lambda} &=(1-\lambda)H_N^{(0)}+\lambda H_N^{(1)},\\
  \mu_\lambda(d\sigma) &=\frac{e^{-H_{N,\lambda}(\sigma)}}{Z_{N,\lambda}}\,d\sigma, \qquad 0\le\lambda\le1.
\end{align*}
Every measure $\mu_\lambda$ has potential Hessian at least $2\kappa I$. Write $\langle\cdot\rangle_\lambda$ for its averages and $\Delta H_N=H_N^{(1)}-H_N^{(0)}$. Then
\begin{align*}
 \|\nabla\Delta H_N(\sigma)\| &\le b_N,\quad b_N= |h_1-h_0|\,\|\bg\| +\|u_1'-u_0'\|_\infty \sqrt{M_N/N}\,\|G\|_{\mathrm{op}}.
\end{align*}
For an observable $A$ independent of $\lambda$,
\begin{align*}
 \frac d{d\lambda}\langle A\rangle_\lambda =-\Cov_\lambda(A,\Delta H_N), \qquad \Var_\lambda(\Delta H_N)\le\frac{b_N^2}{2\kappa}.
\end{align*}
The latter follows from Brascamp-Lieb inequality applied to $\mu_\lambda$. Combining covariance Cauchy--Schwarz with Brascamp--Lieb gives
\begin{align}
 \left|\frac d{d\lambda} \langle\|\sigma\|^2\rangle_\lambda\right| &\le\frac{b_N}{\kappa} \langle\|\sigma\|^2\rangle_\lambda^{1/2},\qquad \left\|\frac d{d\lambda}\langle\sigma\rangle_\lambda\right\| \le\frac{b_N}{2\kappa}. \label{eq:stability}
\end{align}
For the second inequality, apply the covariance bound to $v\cdot\sigma$ and take the supremum over unit vectors $v$.

Let $(\rho_N^\lambda,q_N^\lambda)$ be the physical pair under $\mu_\lambda$. Since $\|\langle\sigma\rangle_\lambda\| \le\langle\|\sigma\|^2\rangle_\lambda^{1/2}$, the preceding inequalities imply
\begin{align*}
 \left|\frac d{d\lambda}\rho_N^\lambda\right| +\left|\frac d{d\lambda}q_N^\lambda\right| \le\frac{2}{\kappa N}\E\left[ b_N\langle\|\sigma\|^2\rangle_\lambda^{1/2}\right].
\end{align*}
The radius bound holds uniformly along this interpolation. Gaussian vector and matrix norm moments then bound the last expression by the right-hand side of~\eqref{eq:pairstability}. Integration in $\lambda$ proves that estimate.

\end{proof}

\begin{remark}
The pressure itself is locally bounded. For the lower bound, apply Jensen's inequality under the Gaussian spin law with mean $h\bg/(2\kappa)$ and covariance $(2\kappa)^{-1}I$, using $u(x)\ge u(0)-D|x|$. For the upper bound, use the concave tangent inequality $u(x)\le u(0)+u'(0)x$ and evaluate the resulting Gaussian integral. These give
\begin{align}
 -\alpha_ND\sqrt{\frac1{2\kappa}+\frac{h^2}{4\kappa^2}} \le& p_N-\alpha_Nu(0)-\frac12\log\frac\pi\kappa -\frac{h^2}{4\kappa} \le\frac{\alpha_Nu'(0)^2}{4\kappa}. \label{eq:twosided}
\end{align}
\end{remark}

\begin{lemma}\label{lem:cavity}
Under~\eqref{eq:H} and $\alpha<10$, every limit point of the physical pair solves~\eqref{eq:RS}, and
\begin{align}
 \rho-q\ge(2\kappa+\alpha D)^{-1}. \label{eq:gap}
\end{align}
\end{lemma}

\begin{proof}
First suppose that the utility has bounded derivatives of orders one through four. The cavity estimates \cite[Propositions~3.2.4 and~3.2.12]{Tala_vol1}, which are limited to $\alpha<10$, give
\begin{align}
 \rho_N &=\frac1{2\kappa+\delta_N(\rho_N,q_N)} +\frac{r_N(\rho_N,q_N)+h^2} {(2\kappa+\delta_N(\rho_N,q_N))^2} +o_N(1),\nonumber\\
  q_N &=\frac{r_N(\rho_N,q_N)+h^2} {(2\kappa+\delta_N(\rho_N,q_N))^2} +o_N(1). \label{eq:cavity}
\end{align}
Here $r_N,\delta_N$ are the functions in~\eqref{eq:rdelta} with $\alpha$ replaced by $\alpha_N$. Lemma~\ref{lem:scalar} gives
\begin{align}
 0\le r(\rho,q)\le\alpha D^2, \qquad 0\le\delta(\rho,q)\le\alpha D. \label{eq:conjugatebounds}
\end{align}
The corresponding finite-size bounds hold with $\alpha_N$. Subtracting the two equations in~\eqref{eq:cavity} shows that every limiting gap satisfies~\eqref{eq:gap}. Taking limits in the equations then gives~\eqref{eq:RS}.

For a utility satisfying only~\eqref{eq:H}, define
\begin{align*}
 u_\epsilon(x)=\E_\xi u(x+\epsilon\xi), \qquad \xi\sim N(0,1).
\end{align*}
These utilities are concave and nonpositive, retain the bounds on the first two derivatives, and have bounded derivatives of all higher orders for each fixed $\epsilon>0$. Moreover,
\begin{align*}
 \|u_\epsilon-u\|_\infty\le D\epsilon, \qquad \|u_\epsilon'-u'\|_\infty\le D\epsilon.
\end{align*}

Fix a subsequence along which the original physical pairs converge to $(\rho,q)$. For each fixed $\epsilon$, choose a limit point $(\rho_\epsilon,q_\epsilon)$ of the smoothed physical pairs along this subsequence. The stability estimate \eqref{eq:pairstability} gives
\begin{align*}
 |q_\epsilon-q|+|\rho_\epsilon-\rho|\le C\epsilon.
\end{align*}
The smooth case applies to $(\rho_\epsilon,q_\epsilon)$. In particular its gap is at least $(2\kappa+\alpha D)^{-1}$, so the same lower bound holds for $\rho-q$.

It remains to pass to the limit in the smoothed cavity equations. On compact sets where $\rho-q$ is bounded away from zero, the Gaussian representations in~\eqref{eq:covscalar}, together with the uniform convergence of $u_\epsilon$ and $u_\epsilon'$, give uniform convergence of the conjugate functions to $r,\delta$. Letting $\epsilon\downarrow0$ therefore proves~\eqref{eq:RS} at $(\rho,q)$.
\end{proof}

\begin{proof}[Proof of Theorem~\ref{thm:physical}]
We first compare each subsequential pressure limit with the trial functional evaluated at the corresponding physical pair. Stationarity from the cavity equations makes their confinement derivatives agree, and the strong-confinement limit fixes the additive constant, proving (i) independently of Theorem~\ref{thm:main}. We then use the pressure formula and compactness of the gradients to prove convergence of the physical pair, and radial localization to show that it realizes the max--min.

Apply Lemma~\ref{lem:regular} and Arzel\`a--Ascoli on compact rectangles in $(0,\infty)\times\mathbb R$. A diagonal extraction shows that every subsequence has a further subsequence along which $p_N$ and its gradient converge locally uniformly to $\widetilde P$ and $\nabla\widetilde P$. The limit is continuously differentiable with locally Lipschitz gradient.

For $h>0$, the identities~\eqref{eq:gradient} then give convergence of the physical pairs to
\begin{align}
 \widetilde\rho &=-\partial_\kappa\widetilde P, & \widetilde q &=-\partial_\kappa\widetilde P -\frac{\partial_h\widetilde P}{h}. \label{eq:subsequencepair}
\end{align}
At each fixed positive field these are locally Lipschitz functions of $\kappa$. By Lemma~\ref{lem:cavity}, they solve~\eqref{eq:RS} at every $\kappa>0$. Their gap is strictly positive, and the second replica-symmetric equation gives $\widetilde q>0$.

To identify the pressure at this pair, differentiate the trial functional, keeping $\alpha,u$ fixed:
\begin{align}
 2F_q &=-r+\frac{q}{(\rho-q)^2}-h^2,\nonumber\\
  2F_\rho &=r-\delta-\frac{q}{(\rho-q)^2} +\frac1{\rho-q}-2\kappa+h^2. \label{eq:Fstationarity}
\end{align}
Both derivatives vanish at a solution of~\eqref{eq:RS}. The limiting pair is locally Lipschitz in $\kappa$, so the composition with $F$ is locally absolutely continuous. Its derivative exists almost everywhere and satisfies
\begin{align}
 \frac d{d\kappa} F(\widetilde\rho,\widetilde q;\kappa,h) &=F_q\,\partial_\kappa\widetilde q +F_\rho\,\partial_\kappa\widetilde\rho +\partial_\kappa F=-\widetilde\rho =\partial_\kappa\widetilde P. \label{eq:physicalchain}
\end{align}
Thus $\widetilde P-F(\widetilde\rho,\widetilde q;\kappa,h)$ is constant in $\kappa$ for each fixed $h>0$.

We determine this constant by sending $\kappa\to\infty$. The pressure bounds~\eqref{eq:twosided} give
\begin{align*}
 \widetilde P(\kappa,h) =\alpha u(0)+\frac12\log\frac\pi\kappa+o_\kappa(1).
\end{align*}
Meanwhile, \eqref{eq:RS} and~\eqref{eq:conjugatebounds} imply
\begin{align*}
 \widetilde\rho-\widetilde q &=\frac1{2\kappa}+O(\kappa^{-2}), & \widetilde q&=O(\kappa^{-2}).
\end{align*}
In particular $\widetilde\rho\to0$, so the scalar pattern term tends to $\alpha u(0)$. Substitution in~\eqref{eq:F} gives
\begin{align*}
 F(\widetilde\rho,\widetilde q;\kappa,h) =\alpha u(0)-\frac12\log(2\kappa)-\frac12+o(1).
\end{align*}
The difference is therefore $C_0$, and
\begin{align*}
 \widetilde P =C_0+F(\widetilde\rho,\widetilde q;\kappa,h), \qquad h>0.
\end{align*}

To include $h=0$, use~\eqref{eq:pairstability} with the utility unchanged. Uniformly in $N$ on compact confinement intervals,
\begin{align*}
 |\rho_N(\kappa,h)-\rho_N(\kappa,0)| +|q_N(\kappa,h)-q_N(\kappa,0)| \le C|h|.
\end{align*}
The limiting pairs at positive fields inherit this bound and therefore have a continuous extension to zero. Comparing the finite-size pair at zero with its value at a positive field, first sending $N\to\infty$ and then $h\downarrow0$, proves convergence to this extension along the chosen subsequence. The cavity equations, the positive-gap bound and the identity for $\widetilde P$ pass to zero field by continuity.

We have shown that every subsequence has a further subsequence along which $p_N-F(\rho_N,q_N)\to C_0$. This proves (i) for the full sequence, independently of Theorem~\ref{thm:main}.

We now use Theorem~\ref{thm:main}, which gives pointwise convergence of $p_N$ to the same function $P$. Every locally uniform limit constructed above must therefore equal $P$. In particular $P$ is continuously differentiable with locally Lipschitz gradient. Compactness and uniqueness of the limit imply that the full sequence of pressure gradients converges locally uniformly. Formula~\eqref{eq:subsequencepair} then gives convergence of the physical pairs for $h>0$, and the same stability estimate extends it to $h=0$. Together with (i), this proves (ii) and (iii).

It remains to identify the limiting pair in the variational problem. Fix $0<\epsilon<\rho_*/2$ and define
\begin{align*}
 A_\epsilon =\{\sigma:|Q_{11}-\rho_*|\le\epsilon\}.
\end{align*}
Concentration from Appendix~\ref{app:logconcave} and convergence of $\rho_N$ give, for all sufficiently large $N$,
\begin{align*}
 \E\langle\ind_{A_\epsilon^c}\rangle \le\frac{C}{N\epsilon^2}.
\end{align*}
Hence the disorder event
\begin{align*}
 E_N=\{\langle\ind_{A_\epsilon}\rangle\ge1/2\}
\end{align*}
has probability tending to one. On $E_N$, restricting the partition function to $A_\epsilon$ changes its logarithm by at most $\log2$.

For completeness, this comparison also holds at the level of expected pressures. Set
\begin{align*}
 \Delta_{N,\epsilon} =\frac1N\bigl(\log Z_N-\log Z_{A_\epsilon}(u)\bigr)\ge0.
\end{align*}
Gaussian Poincar\'e gives variance $O(N)$ for both logarithms: use the moment bound for the full measure and $Q_{11}\le\rho_*+\epsilon$ for the restricted measure. Thus $\Var(\Delta_{N,\epsilon})\le C/N$. Since $\Delta_{N,\epsilon}\le(\log2)/N$ on $E_N$, we have
\begin{align*}
 \Var(\Delta_{N,\epsilon}) &\ge\E\left[ \bigl(\Delta_{N,\epsilon}-\E\Delta_{N,\epsilon}\bigr)^2 \ind_{E_N}\right] \ge \left(\E\Delta_{N,\epsilon}-\frac{\log2}{N}\right)_+^2 \mathbb P(E_N).
\end{align*}
Indeed, if the mean exceeds $(\log2)/N$, every value on $E_N$ lies at least their difference below the mean; otherwise the last lower bound is zero. Using $\Var(\Delta_{N,\epsilon})\le C/N$ and $\mathbb P(E_N)\to1$, we obtain
\begin{align*}
 0\le\E\Delta_{N,\epsilon} \le\frac{\log2}{N} +\sqrt{\frac{C}{N\mathbb P(E_N)}} \longrightarrow0.
\end{align*}
Consequently,
\begin{align*}
 \frac1N\E\log Z_{A_\epsilon}(u) =p_N-\E\Delta_{N,\epsilon} \longrightarrow P.
\end{align*}

Applying~\eqref{eq:annulus} to this shell gives
\begin{align*}
 P\le\sup_{|\rho-\rho_*|\le\epsilon}w(\rho).
\end{align*}
Continuity of $w$, followed by $\epsilon\downarrow0$, yields
\begin{align*}
 P\le w(\rho_*)\le\max_{\rho>0}w(\rho)=P.
\end{align*}
Thus $\rho_*$ maximizes $w$. Finally, (i) and convergence of the pair give
\begin{align*}
 F(\rho_*,q_*) =P-C_0 =w(\rho_*)-C_0 =\min_{0\le q<\rho_*}F(\rho_*,q).
\end{align*}
This proves (iv).
\end{proof}

\section{Conclusions}

We have determined the limiting pressure of the Shcherbina--Tirozzi model with concave utility at every pattern density. It is the max--min of the replica-symmetric functional over two numbers, the self-overlap and the replica overlap. The proof shows that fixing the self-overlap is enough to recover a replica-symmetric upper bound, although the measure on the sphere is no longer log-concave. A separate argument, independent of the variational bounds, identifies the pressure with the same functional at the physical overlaps. Together, the two results show that the overlaps selected by the Gibbs measure converge and realize the max--min.

A direct computation shows that the path formula of~\cite[Theorem~1.4]{FuSohn26}, restricted to constant paths, is the right-hand side of~\eqref{eq:main}. Combined with Theorem~\ref{thm:main}, that formula therefore has, in the concave class, the same value as its restriction to constant paths.

Three questions are left open. The physical-pair results are proved for pattern densities below ten. This restriction comes from the range in which Talagrand's cavity estimates are stated, not from the method, and the pressure formula is free of it; extending those estimates to arbitrary fixed density would remove it. Uniqueness of the solutions of the replica-symmetric equations~\cite[Research Problem~3.2.13]{Tala_vol1} is not addressed: our results select the physical solution and do not exclude others. Finally, the hard-constraint volume problem of~\cite{ShcherbinaTirozzi2003} is not covered by the smooth utilities considered here.

The upper bound at fixed radius, Proposition~\ref{prop:sphere}, holds for every bounded Lipschitz utility and every reference measure on the sphere. Combining it with the alignment constraints and non-Gaussian priors of~\cite{CCGM26} is a natural next step.

In a companion work, we develop a general upper-bound method for spin glasses and a broad class of perceptron models~\cite{CCGMUpperBounds26,UnifiedNonconvexSpinGlasses}. The present proof takes the direct route afforded by the concave structure of the model.

\appendix

\section{Overlap concentration for the log-concave interpolation}
\label{app:logconcave}

We record a uniform version of the concentration estimate used in the lower bound and at the original Gibbs measure. In~\eqref{eq:lowerH}, allow the three pattern variances and the field variance to vary independently over compact nonnegative intervals, keeping the extra confinement nonnegative. Write the pattern arguments as
\begin{align*}
 S=\sqrt{a/N}\,Z\sigma+\sqrt b\,v+\sqrt c\,\xi.
\end{align*}
Here $Z,v,z,\bg$ are quenched Gaussian disorder, while $\xi$ is integrated against standard Gaussian measure. Equivalently, the joint Gibbs density in $(\sigma,\xi)$ is proportional to $e^{-V_N(\sigma,\xi)}$, where
\begin{align*}
 V_N(\sigma,\xi) =\left(\kappa+\frac\delta2\right)\|\sigma\|^2 +\frac12\|\xi\|^2-\sum_{\mu\le M_N}u(S_\mu) -(\sqrt r\,z+h\bg)\cdot\sigma.
\end{align*}
Concavity of $u$ makes the pattern contribution to the Hessian positive semidefinite. Constants below depend on these intervals and a positive lower bound for the original confinement, but not on the system size. Integration by parts in the spins gives
\begin{align*}
 (2\kappa+\delta)\la\|\sigma\|^2\ra &\le N+B_N\la\|\sigma\|^2\ra^{1/2},\\
  B_N&=D\sqrt{\alpha_Na}\,\|Z\|_{\mathrm{op}} +\|\sqrt r\,z+h\bg\|.
\end{align*}
Consequently there are random bounds with moments of every fixed order, uniformly in the system size, such that
\begin{align}
 \la Q_{11}\ra\le\Theta_N :=\kappa^{-1}+\frac{B_N^2}{4\kappa^2N}. \label{eq:radiusmoments}
\end{align}
The moment assertion follows from the Gaussian matrix norm estimate and Gaussian vector moments.

The joint Gibbs potential in the spins and annealed variables has Hessian bounded below by the block diagonal matrix with blocks $2\kappa I_N$ and $I_{M_N}$. Brascamp--Lieb gives
\begin{align}
 \Var_{\la\cdot\ra}(A) \le\frac1{2\kappa}\la\|\nabla_\sigma A\|^2\ra +\la\|\nabla_\xi A\|^2\ra, \label{eq:BL}
\end{align}
with sums over replicas when appropriate. For either of the two overlaps under consideration this implies
\begin{align*}
 \Var_{\la\cdot\ra}(Q_{ab})\le\frac{C\Theta_N}{N}.
\end{align*}
To control disorder fluctuations, differentiate its Gibbs mean in an arbitrary unit direction of each Gaussian disorder block. The derivative is its covariance with the corresponding derivative of the Hamiltonian. For the vector fields this latter observable is a bounded multiple of a linear spin statistic or of a unit linear combination of the pattern derivatives. For a unit Frobenius direction $W$ of the matrix disorder it is a bounded multiple of
\begin{align*}
 N^{-1/2}u'(S)\cdot W\sigma.
\end{align*}
Its spin gradient is bounded by a constant times
\begin{align*}
 \frac{\|Z\|_{\mathrm{op}}\|\sigma\|}{N}+1,
\end{align*}
and its annealed-variable gradient by a constant times the spin norm divided by $\sqrt N$. Thus covariance Cauchy--Schwarz and~\eqref{eq:BL}, taking the supremum over unit directions in each block, give
\begin{align*}
 \|\nabla\la Q_{ab}\ra\|^2 \le C(1+\Theta_N)(1+\|Z\|_{\mathrm{op}}^2/N) \Var_{\la\cdot\ra}(Q_{ab}).
\end{align*}
The supremum is taken before averaging over disorder, so no factor from the number of matrix entries appears. Gaussian Poincar\'e and the uniform moments in~\eqref{eq:radiusmoments} give the first bound below. For the second, use the variance decomposition
\begin{align*}
 \E\la(Q_{ab}-\E\la Q_{ab}\ra)^2\ra =\E\Var_{\la\cdot\ra}(Q_{ab})+\Var(\la Q_{ab}\ra).
\end{align*}
Thus
\begin{align}
 \Var(\la Q_{ab}\ra)\le C/N, \qquad \E\la(Q_{ab}-\E\la Q_{ab}\ra)^2\ra\le C/N, \qquad ab\in\{11,12\}. \label{eq:concentration}
\end{align}
These estimates apply throughout the adaptive lower-bound path, and to the original measure used in the physical-pair argument.

\section{Cascade perturbations and synchronization}\label{app:GG}

Here we justify the uniform assertions used in the spherical proof. Enumerate all pairs of nonnegative integers other than the zero pair as $(a_j,b_j)$. There are independent Gaussian processes $Y_j$ with covariances
\begin{align}
 C_j(1,2):=\E Y_j(\sigma^1,a^1)Y_j(\sigma^2,a^2) =T_{12}^{a_j}(Q_{12}/\rho)^{b_j}, \qquad T_{12}=L_{12}/k.\label{eq:probes}
\end{align}
These kernels are positive semidefinite with unit diagonal. Use their tree realization by independent Gaussian tensor marks at the vertices, including a root mark common to all leaves. When $a_j=0$, the process is carried entirely by this root mark. For fixed finite $J$, take
\begin{align}
 \mathcal V_{N,x}=\tau_N\sum_{j=1}^J2^{-j}x_jY_j, \qquad \tau_N=N^{1/3}, \qquad x\in D_J=[1/2,3/2]^J.\label{eq:perturbation}
\end{align}
Gaussian interpolation bounds its pressure contribution between zero and a constant times $\tau_N^2/N$, uniformly in the other parameters.

Condition on the patterns with their Poisson number, the field $z$, and the root marks; we call these the common disorder. Each leaf partition function $\Xi_a$ is a positive function of independent marks along its ancestral line and has finite first moment. The marked-cascade transformation of~\cite[Lemma~3.1 and Corollary 3.2]{PanchenkoTalagrand07} therefore applies and preserves the entire tree overlap array after disorder averaging.

Under the corresponding tilted branching law, let $\bar\sigma(a)$ be the mean spin at a leaf and $\mathsf b_\ell$ its conditional expectation given the marks shared by two leaves at level $\ell$. The same transformation and conditional independence after branching give
\begin{align*}
 q_\ell(t,x)=\frac1N\E\E'\|\mathsf b_\ell\|^2,
\end{align*}
where $\E'$ averages the tilted marks conditional on the common disorder. The vectors $\mathsf b_\ell$ form a Doob martingale, so their second moments are nondecreasing and bounded by $N\rho$. This proves~\eqref{eq:means}.

For fixed cascade depth and on the larger cube $[1/4,7/4]^J$, the perturbed logarithm satisfies
\begin{align}
 \Var(X_N)&\le C_k(N+\tau_N^2+1),\nonumber\\
 v_N:=\sup\E|X_N-\E X_N|&\le C_k(\sqrt N+\tau_N+1).\label{eq:Xconcentration}
\end{align}
The supremum includes time, bounded radius and field ranges, and all reference measures. To verify this uniformity, let $X_0$ be the nested logarithmic average over the nonroot marks:
\begin{align*}
 X_{k-1}(a)=\log\Xi_a,\qquad X_{d-1}=\theta_d^{-1}\log\E_d e^{\theta_dX_d},\qquad 1\le d\le k-1,
\end{align*}
where $\E_d$ integrates the marks of depth $d$. Thus $X_0$ depends only on the common disorder. The same marked-cascade transformation gives
\begin{align*}
 X_N=X_0+\log\mathcal W'-\log\mathcal W,
\end{align*}
where $\mathcal W$ is the total unnormalized cascade mass and, conditional on the common disorder, $\mathcal W'$ has the same law. The logarithmic difference has conditional mean zero and second moment at most $4\Var(\log\mathcal W)$, a finite constant for fixed depth. Here we use the standard finite-variance property of the logarithm of the positive stable cascade mass~\cite[Chapter~2]{Pan13}.

The coefficient of the common Gaussian field and root marks in each leaf exponent has squared norm at most $C(N+\tau_N^2)$. Each step of the nested average preserves this gradient bound, so Gaussian Poincar\'e controls the corresponding fluctuations of $X_0$. Replacing a pattern row changes each leaf logarithm, and hence $X_0$, by at most $\osc(u)$; adding one changes it by at most $\|u\|_\infty$. Efron--Stein and the Poisson count variance therefore contribute at most $CN$. Together with the preceding decomposition, this proves~\eqref{eq:Xconcentration}, uniformly over the stated parameters and reference measures.

Write the Ghirlanda--Guerra defect of each probe as
\begin{align}
 \Delta_{n,j} =\sup_{\|\psi\|_\infty\le1}\Bigg|\E\la\psi C_j(1,n+1)\ra -\frac1n\E\la\psi\ra\E\la C_j(1,2)\ra-\frac1n\sum_{b=2}^n\E\la\psi C_j(1,b)\ra\Bigg|.\label{eq:defect}
\end{align}
The tests depend on the first $n$ spin and tree overlaps. Apply the Gaussian perturbation argument of~\cite[Section~3.2]{Pan13} to each probe. Convexity in $x_j$ controls the fluctuations of the pressure derivative by difference quotients on the larger cube; Gaussian integration by parts then bounds the defect. Optimizing the difference-quotient width gives, for fixed $n,j$ and all sufficiently large $N$,
\begin{align}
 \int_{D_J}\Delta_{n,j}(t,x)\,dx\le C_{n,j}\left(\tau_N^{-1}+\frac{\sqrt{v_N}}{\tau_N}\right)\longrightarrow0.\label{eq:GGaverage}
\end{align}
The constants are uniform in the remaining parameters, by~\eqref{eq:Xconcentration}.

Finally apply~\cite[Theorem~5.3 and Proposition~5.5]{Mou21} to the two Gram overlaps in~\eqref{eq:probes}. The spin vectors are normalized to unit norm. The tree vectors can be represented as the sum of the unit vectors on their ancestral lines, divided by $\sqrt k$; their overlap is $T_{12}$. This overlap is uniform on the $k$ equally spaced levels. For each positive $\eta$, that proposition requires only finitely many Ghirlanda--Guerra tests at a fixed accuracy. Their kernels are powers of linear combinations of the two overlaps, and hence finite linear combinations of the monomials in~\eqref{eq:probes}. Choose $J$ to include all of them, and let $\mathcal I$ be the resulting finite collection of test indices $(n,j)$. Let $\gamma>0$ be a defect tolerance small enough for the prescribed synchronization accuracy. The exceptional set used in Section~\ref{sec:sphere} is
\begin{align*}
 B_N(t)=\left\{x\in D_J: \max_{(n,j)\in\mathcal I}\Delta_{n,j}(t,x)>\gamma\right\}.
\end{align*}
Markov's inequality gives
\begin{align*}
 \sup_t|B_N(t)| \le\frac1\gamma\sum_{(n,j)\in\mathcal I} \sup_t\int_{D_J}\Delta_{n,j}(t,x)\,dx \longrightarrow0.
\end{align*}
Both $J$ and $\gamma$ are fixed before $N$ tends to infinity. On the complement of $B_N(t)$, the conditional-variance estimate is~\eqref{eq:sync}. The defects and exceptional sets are measurable: the supremum over tests can equivalently be taken over a countable dense family of continuous functions on the compact overlap space. This completes the justification of the spherical proof.

\bibliographystyle{plainnat}
\bibliography{references}
\end{document}